\documentclass[conference]{IEEEtran}
\IEEEoverridecommandlockouts
\usepackage{amsmath,amssymb,amsthm}
\usepackage{graphicx}
\usepackage{booktabs}
\usepackage{cite}
\usepackage{url}
\usepackage{balance}
\usepackage{microtype}
\usepackage{algorithm}
\usepackage{algpseudocode}
\usepackage[hidelinks]{hyperref}
\hypersetup{
  pdftitle={Harmfulness-Aware Vehicle-Based Relay for Collaborative Autonomous Driving},
  pdfauthor={Juntong Liu, Kangkang Sun, Jianhua Li, Xiuzhen Chen},
  pdfsubject={Author preprint for arXiv},
  pdfkeywords={Intelligent transportation systems, autonomous driving, vehicle-based collaborative learning, Lyapunov optimization}
}
\newtheorem{proposition}{Proposition}

\title{Harmfulness-Aware Vehicle-Based Relay for Collaborative Autonomous Driving}

\author{
\IEEEauthorblockN{Juntong Liu, Kangkang Sun, Jianhua Li, and Xiuzhen Chen}
\IEEEauthorblockA{\textit{Shanghai Key Laboratory of Integrated Administration Technologies for Information Security, School of Computer Science}\\
\textit{Shanghai Jiao Tong University, Shanghai 200240, China}\\
\{ljttt0824,szpsunkk,lijh888,chenxz\}@sjtu.edu.cn}
\thanks{Supported in part by the National Natural Science Foundation of China under Grants 62501397 and 62572314. Juntong Liu and Kangkang Sun contributed equally. Corresponding authors: Xiuzhen Chen and Jianhua Li.}
}

\IEEEaftertitletext{%
\begin{center}
\begin{minipage}{0.96\textwidth}
\footnotesize\itshape
This work has been submitted to the IEEE for possible publication. Copyright may be transferred without notice, after which this version may no longer be accessible.
\end{minipage}
\end{center}
}

\begin{document}
\setlength{\abovedisplayskip}{3.2pt plus 1pt minus 1pt}
\setlength{\belowdisplayskip}{3.2pt plus 1pt minus 1pt}
\maketitle

\begin{abstract}
Roadside servers can improve perception models for autonomous driving by sharing updates from different traffic environments. When backhaul is costly and coverage areas do not overlap, passing vehicles can carry these updates between servers. Short contacts may prevent a single vehicle from receiving a full model, and even timely updates can increase loss at the destination. We propose a harmfulness-aware vehicle-based relay scheme for model fusion. It selects source models, fusion weights and carrier counts, splitting updates across vehicles under per-frame byte and energy checks. Only complete, verified model sets enter fusion. Harmfulness is the loss difference between matched training runs with and without model fusion, and delayed feedback guides future requests. On BDD100K, worst-group harmfulness falls by 31.5\% versus single-carrier affinity. On KITTI, road and car IoU gain 2.62 and 5.21 percentage points, respectively, over local-only training.
\end{abstract}


\section{Introduction}
Roadside edge servers, or ESs, can support autonomous driving by maintaining perception models for the roads they serve~\cite{rsusurvey}. A segmentation model trained on a busy urban intersection may see few examples of the lighting, road layouts and traffic patterns common along a neighboring highway~\cite{bdd,kitti}. Sharing model updates gives each ES access to experience from other regions while keeping raw camera images local.

The cost of sharing these updates depends on how the regions are connected. Where roadside infrastructure is sparse or obstructions interrupt radio coverage~\cite{urban,field}, a vehicle may leave one ES well before entering the next coverage area. If backhaul is costly, the vehicle can receive a model update over a vehicle-to-infrastructure link, carry it along its route and upload it at the next ES. The time between these V2I contacts ages the update, while the duration of each contact limits the bytes transferred.

The target ES faces two problems when requesting several models. First, \emph{delivery delays} arise when short contacts force a source to split its model across vehicles. Fusion must wait for the last shard from every source. Second, \emph{harmful fusion} occurs when combining models increases loss on local scenes, even if all updates arrive on time.

Mobile caching and staleness control improve availability and freshness~\cite{cached,dystop}, while task affinity estimates compatibility~\cite{affinity}. None directly measures how a set of models affects local loss. We let the target plan requests before sources assign vehicles at contact, then use paired training runs~\cite{icc} to assess each fused set. Our contributions follow:
\begin{itemize}
\item \textbf{Vehicle-based relay scheme:} We design multi-source relaying across disjoint ES regions with distinct carriers for model fragments, frozen versions, per-frame budgets and complete-set fusion.
\item \textbf{Harmfulness-aware scheduling and analysis:} Using target-dependent harmfulness, we propose queue scheduling with delayed feedback and derive one-step interaction and finite-horizon queue bounds.
\item \textbf{Autonomous-driving validation:} Across 12 hard-budget BDD100K blocks and 200 probe-isolated KITTI driving scenes, our method cuts worst-group harmfulness by 31.5\% over single-carrier affinity and 23.5\% over single-carrier scheduling, improves median and worst-server mIoU by 0.43 and 0.98 percentage points under 25\%-shorter contacts, gains 2.62 road and 5.21 car IoU percentage points over local training, and finds negative same-action correlations between harmfulness and mIoU change, $\bar{\rho}=-0.58$ on BDD100K and $-0.59$ on KITTI.
\end{itemize}

\section{Related Work}
Our work bridges two active areas in vehicular edge intelligence: decentralized federated learning (DFL) under heterogeneity and relay-assisted model sharing across mobile networks.

\emph{Decentralized Federated Learning:} Removing central parameter servers enables peer edge servers to collaborate directly under non-IID data, wireless impairments and asynchrony. DySTop~\cite{dystop} dynamically balances staleness control and topology construction in asynchronous DFL, while Cached-DFL~\cite{cached} caches peer models on mobile agents to overcome sporadic links. In vehicular environments, mobility-aware multi-task DFL~\cite{vehicular} and imperfect-channel DFL~\cite{channel} analyze transport overhead and noisy wireless channels, whereas task-affinity weighting~\cite{affinity} scores cross-node compatibility for heterogeneous semantic tasks. However, these DFL schemes assume direct peer connectivity or rely solely on pre-fusion similarity proxies; they neither resolve atomic multi-vehicle model sharding over brief contacts nor evaluate whether a combined multi-source update actually degrades post-fusion target loss.

\emph{Relay-Assisted Vehicular Edge Learning:} Passing vehicles have been widely explored as mobile relays to bridge sparse roadside infrastructure. MIDDLE~\cite{middle} harnesses device-edge-cloud mobility across edge domains, FedOC~\cite{fedoc} relies on client relays traversing overlapping server coverage, and FedRelay~\cite{fedrelay} as well as cluster-based VANET hierarchical FL~\cite{vanet} optimize relay selection and multi-hop forwarding. Our earlier study~\cite{icc} introduced AoI-aware paired harmfulness for single-source inter-edge relaying. Yet existing relay architectures assume overlapping coverage, single-carrier full-model transfers, or additive single-update scores. Across disjoint roadside regions with short V2I contacts, sharding across multiple vehicles introduces last-shard stalls, failed-frame budget waste and non-additive cross-source interactions, motivating our version-bound sharding, pre-frame budget gate and complete-set harmfulness feedback.

\section{Version-Bound Collaborative Model Sharing}\label{sec:model}
This section models version-bound collaborative model sharing in ITS. Sec.~\ref{sec:delivery} describes carrier assignment and delivery, and Sec.~\ref{sec:harm} defines complete-set harmfulness and tail risk.

\begin{figure}[!t]
\centering
\includegraphics[width=0.90\columnwidth]{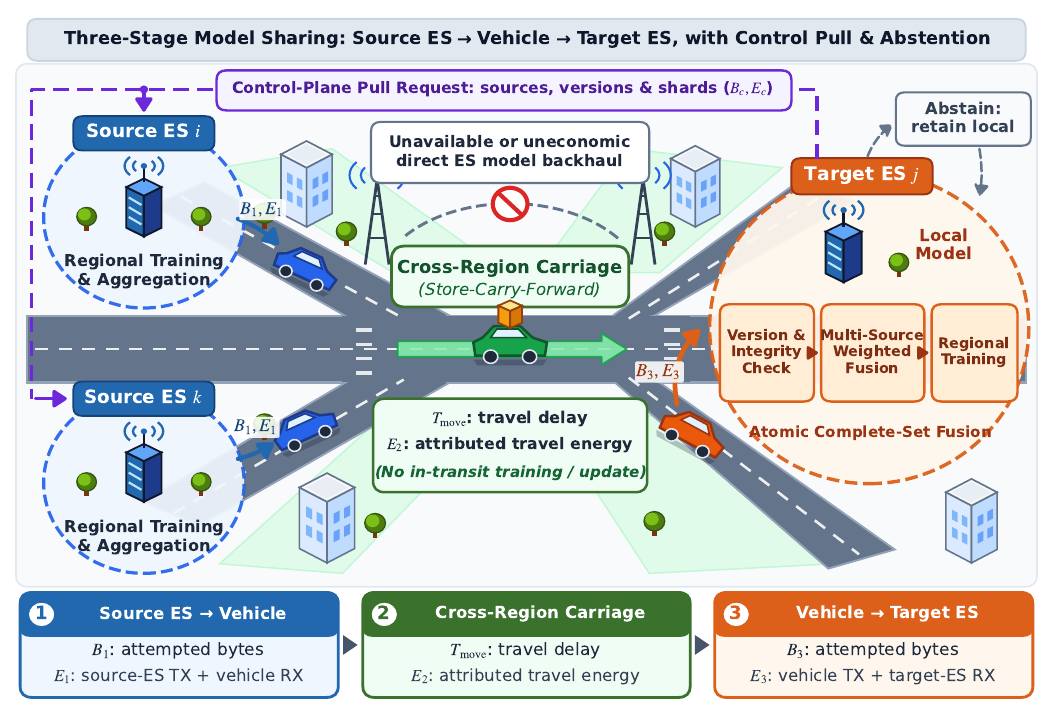}
\caption{Two-layer, three-stage vehicular model sharing across disjoint ES regions without direct bulk backhaul: target ES $j$ sends lightweight control-plane pull requests, selected sources shard frozen updates across passing vehicles without in-transit training, and complete sets fuse atomically ($S=\varnothing$ retains the local model).}
\label{fig:scenario}
\end{figure}

\subsection{From Source Aggregation to Target Fusion}\label{sec:delivery}
Figure~\ref{fig:scenario} shows roadside ESs $\mathcal{E}$ serving non-overlapping regions along a corridor, with vehicles $\mathcal{V}$ following existing routes between regions without direct bulk backhaul. Each ES $j\in\mathcal{E}$ minimizes its regional perception risk
\begin{equation}
F_j(w)=\mathbb{E}_{(x,y)\sim\mathcal{D}_j}[\ell(w;x,y)],
\end{equation}
and measures quality $Q_j^R$ by mean intersection over union (mIoU) after $R$ training rounds and transport drain. Network quality $Q_{\rm net}^R=\sum_j\omega_j Q_j^R$ gives each server equal weight in the replays.

At request epoch $t$, target $j$ records the action ID, selected sources $S_j^t$, frozen versions $s(i)$, weights and shard counts. Write $x_{ij}^t=\mathbf1\{i\in S_j^t\}$. Source $i$ partitions its update into $k_i$ disjoint shards. At contact events let $y_{ijv\ell}^t$ indicate assignment of shard $\ell$ to vehicle $v$. For a completed assignment,
\begin{equation}
\sum_v y_{ijv\ell}^t=x_{ij}^t,\quad \sum_{\ell=1}^{k_i}y_{ijv\ell}^t\le1,\quad y_{ijv\ell}^t\in\{0,1\}.
\label{eq:assign}
\end{equation}

Pending shards may remain unassigned. Different shards of one source require distinct carriers. Across sources the same vehicle shares its cache $C_v$ and radio. Packet feasibility $\mathcal F_{\rm packet}$ requires buffered bytes at each instant to stay within $C_v$, source reception before forwarding, and $\sum_{f\in w}8b_f/R_f\le |w|$ on every shared half-duplex window $w$. Frame sizes $b_f$ include headers, failed attempts, retries and ACKs charged to the corresponding leg. An executed action $a_j^t=(S_j^t,V_j^t,\alpha_j^t)$ includes one ordered carrier list per source; the target chooses shard counts first and sources bind vehicles later, with abstention legal. For $N$ distinct eligible vehicles, $P(N,k)=N!/(N-k)!$ bounds the ordered choices for one source, while the active contact pool may be smaller still.

For source downlink, carriage, target uplink and control signaling ($c$), the incremental cost model is
\begin{equation}
\resizebox{0.86\columnwidth}{!}{$\displaystyle B_2=E_2=0,\quad E_h=\sum_{f\in h}(P_{\rm tx}+P_{\rm rx})8b_f/R_f,\quad h=1,3,c.$}
\label{eq:energy}
\end{equation}

Carriage on an unchanged route sends no model frames. This boundary excludes propulsion, storage and training. A distance attribution would add $e_{\rm km}D$ for distance $D$. We assume summary signaling is available and charge it at the same nominal rate, with endpoint transmit and receive powers $P_{\rm tx}$ and $P_{\rm rx}$.

Let $r_{i\ell}$ denote verified shard arrival and $\tau_i$ model generation. With $u$ the first eligible fusion instant,
\begin{equation}
\resizebox{0.86\columnwidth}{!}{$\displaystyle r_i=\max_\ell r_{i\ell},\quad u\ge\max_{i\in S_j^t} r_i,\quad A_{ij}^{\rm use}=(r_i-\tau_i)+(u-r_i).$}
\label{eq:aoi}
\end{equation}

Thus the use age includes waiting after reception. The target checks every version at $u$. Missing, invalid or expired sets receive no partial weight. Here fusion means a weighted average of local and incoming model parameters, not a combination of sensor readings or driving commands. For a valid complete set $D_j^t=S_j^t$, using the current local model $w_j(u^-)$,
\begin{equation}
w_j(u^+)=\Bigl(1-\sum_{i\in D_j^t}\alpha_{ij}^t\Bigr)w_j(u^-)+\sum_{i\in D_j^t}\alpha_{ij}^t w_i^{s(i)},
\label{eq:fusion}
\end{equation}
subject to $0\le\alpha_{ij}^t\le\alpha_{\max}x_{ij}^t$ and $\sum_{i\in S_j^t}\alpha_{ij}^t\le\alpha_{\mathrm{tot}}\le 1$. Vehicles never train, aggregate, or modify parameters in transit.

\subsection{Paired Counterfactual Harmfulness and Tail Risk}\label{sec:harm}
At fusion, start matched local-training twins from $w_j(u^+)$ and $w_j(u^-)$ with identical random streams. For target group $g$ and loss $F_{jg}$, define~\cite{icc}
\begin{equation}
H_{jg}^K=-U_{jg}^K=\sum_{k=1}^{K}\gamma^{k-1}[F_{jg}(w_k^{\rm on})-F_{jg}(w_k^{\rm off})],
\label{eq:harm}
\end{equation}
where $k$ counts simulated steps after fusion. Positive values indicate harmfulness. The policy receives a scalar target loss difference $H_j^K$ only upon feedback release. For evaluation, average finite fusion labels within each target group to obtain $\bar H_{jg}$. Abstentions and incomplete sets provide no fusion label. For $X_j=\bar H_{jg}$ sampled uniformly over observed groups of target $j$, conditional value at risk (CVaR) has the representation~\cite{cvar}
\begin{equation}
\mathrm{CVaR}_q(X_j)=\min_{\eta_j\in\mathbb{R}}\left\{\eta_j+\frac{1}{1-q}\mathbb{E}\bigl[(X_j-\eta_j)_+\bigr]\right\}.
\label{eq:cvar}
\end{equation}

\section{Joint Relaying and Fusion}
\subsection{Optimization Objective}
For the relay system in Sec.~\ref{sec:model}, we maximize final network quality subject to the following constraints:
\begin{align}
(\mathbf{P0}):\ \max_{\pi,\{\eta_j\}}\ & \mathbb{E}_{\pi}\!\left[Q_{\mathrm{net}}^{R}\right]=\sum_{j\in\mathcal{E}}\omega_j\,\mathbb{E}_{\pi}\!\left[Q_j^{R}\right] \label{eq:p0}\\
\text{s.t.}\
& \mathbb{E}_{\pi}[B_{\mathrm{tot}}]\le B_{\max},\ \mathbb{E}_{\pi}[E_{\mathrm{tot}}]\le E_{\max}, \tag{8a}\label{eq:c1}\\
& \eta_j+\tfrac{1}{1-q}\mathbb{E}_{\pi}[(X_j-\eta_j)_+]\le \varepsilon_j,\ \forall j\in\mathcal{E}_{\mathrm{elig}}, \tag{8b}\label{eq:c2}\\
& \mathbb{E}_{\pi}[Q_j^R]\ge q_j^{\min},\ \forall j\in\mathcal{E},\quad \mathrm{Cov}(\pi)\ge \kappa, \tag{8c}\label{eq:c3}\\
& A_{ij}^{\rm use}\le A_{\max},\quad u\le d_j^t,\quad \mathcal F_{\rm packet},\tag{8d}\label{eq:c4}\\
& 0\le\alpha_{ij}^t\le\alpha_{\max}x_{ij}^t,\ \textstyle\sum_{i}\alpha_{ij}^t\le\alpha_{\mathrm{tot}}, \tag{8e}\label{eq:c5}\\
& a_j^t=(S_j^t,V_j^t,\alpha_j^t)\in\mathcal{A}_j,\ S_j^t=\varnothing\text{ allowed}, \tag{8f}\label{eq:c6}
\end{align}
subject to shard assignment~\eqref{eq:assign}.

Constraint~\eqref{eq:c1} caps $B_{\rm tot}=B_1+B_3+B_c$ and $E_{\rm tot}=E_1+E_2+E_3+E_c$ over training and drain. $B_h$ and $E_h$ denote bytes and radio energy for source downlink, target uplink and signaling for $h=1,3,c$, respectively. Carriage energy $E_2$ is zero on unchanged routes. Equation~\eqref{eq:c2} limits target tail loss for eligible servers with observed labels. Missing support leaves risk unevaluated. Equation~\eqref{eq:c3} protects regional quality and service coverage, the fraction of eligible targets fusing an update averaged over training rounds. Constraints~\eqref{eq:c4}--\eqref{eq:c6} govern packet scheduling, age and deadline at fusion, weights and abstention. Failed transfers still incur cost.

With fixed signaling and nonnegative additional transmission costs, abstention minimizes communication if local quality suffices, $\kappa=0$ and the risk rule exempts inactivity. A nonempty request sending no frames can tie. Maximizing quality allows a costly update to compete with abstention.

\begin{figure}[!t]
\centering
\includegraphics[width=0.86\columnwidth]{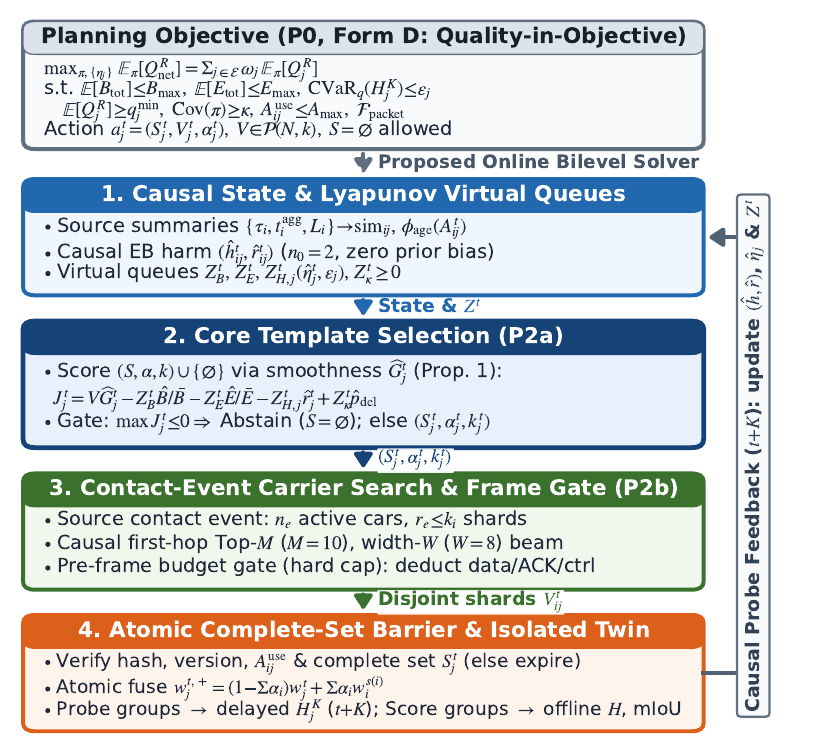}
\caption{Bilevel online control loop in isolated replays. Target-side virtual queues and shrinkage proxies rank templates $(S,\alpha,k)$ before contact-driven vehicle assignment with pre-frame budget admission; isolated probe groups supply delayed feedback while disjoint scoring groups evaluate harmfulness and mIoU.}
\label{fig:method}
\end{figure}

\subsection{Theoretical Analysis}
We use a local interaction bound and queue penalties to approximate full-horizon \hyperref[eq:p0]{P0} by per-round \hyperref[eq:p1]{P1}, then bound cumulative queue residuals without assuming equivalence.

\textbf{1) Local loss interaction.} For the following calculation write $w_j^t=w_j(u^-)$ and $w_j^{t,+}=w_j(u^+)$. Let $\Delta_{ij}^t=w_i^{s(i)}-w_j^t$, $\delta_i=\alpha_{ij}^t\Delta_{ij}^t$, and $\delta=\sum_{i\in S}\delta_i$. Define the instantaneous non-additive fusion interaction residual $I_j^{\mathrm{inst}}=F_j(w_j^t+\delta)-F_j(w_j^t)-\sum_{i\in S}[F_j(w_j^t+\delta_i)-F_j(w_j^t)]$.

\begin{proposition}[One-Step Non-Additive Interaction Bound]
If $\nabla F_j$ is $L_j$-Lipschitz continuous, then
\begin{equation}
|I_j^{\mathrm{inst}}|\le L_j\!\sum_{i<m\in S}\!\alpha_{ij}^t\alpha_{mj}^t\|\Delta_{ij}^t\|\,\|\Delta_{mj}^t\|,
\label{eq:interaction}
\end{equation}
and the one-step risk reduction upon atomic fusion obeys
\begin{equation}
\resizebox{0.86\columnwidth}{!}{$\displaystyle
\begin{aligned}
F_j(w_j^t)-F_j(w_j^{t,+})\ge &-\!\sum_{i\in S}\alpha_{ij}^t\langle\nabla F_j(w_j^t),\Delta_{ij}^t\rangle\\
&-\frac{L_j}{2}\sum_{i\in S}(\alpha_{ij}^t)^2\|\Delta_{ij}^t\|^2 - |I_j^{\mathrm{inst}}|.
\end{aligned}$}
\label{eq:smooth_gain}
\end{equation}
\end{proposition}

\textit{Proof.} Ordering $S$ arbitrarily with $p_i=\sum_{m<i}\delta_m$, the fundamental theorem of calculus gives $I_j^{\mathrm{inst}}=\sum_{i\in S}\int_0^1[\nabla F_j(w_j^t+p_i+\tau\delta_i)-\nabla F_j(w_j^t+\tau\delta_i)]^\top\delta_i\,d\tau$. By $L_j$-Lipschitzness and Cauchy--Schwarz, term $i$ is bounded by $L_j\|p_i\|\|\delta_i\|\le L_j\sum_{m<i}\|\delta_m\|\|\delta_i\|$, yielding \eqref{eq:interaction}. Summing the descent lemma across each $\delta_i$ and subtracting $|I_j^{\rm inst}|$ gives~\eqref{eq:smooth_gain}.\hfill\qedsymbol

This bound controls instantaneous interaction magnitude but not sign or $K$-step mIoU; we therefore combine affinity, freshness and historical feedback as pre-transfer proxies.

For completed actions $m\in\mathcal H_{ij}^t$ containing source $i$ ($r_{\rm gen}<t$, $r_{\rm avail}\le t$) with weight share $\tilde w_m$ and $W_{ij}^t=\sum_{m}\tilde w_m$, zero-prior shrinkage ($n_0>0$) gives
\begin{equation}
\resizebox{0.86\columnwidth}{!}{$\displaystyle \hat{h}_{ij}^t=\frac{\sum_{m\in\mathcal{H}_{ij}^t}\tilde{w}_m H_m}{n_0+W_{ij}^t},\qquad \hat{r}_{ij}^t=\frac{\sum_{m\in\mathcal{H}_{ij}^t}\tilde{w}_m(H_m)_+}{n_0+W_{ij}^t}.$}
\label{eq:eb}
\end{equation}

Combining cosine task-signature similarity $\mathrm{sim}_{ij}=\cos(\tau_j,\tau_i)$ and AoI freshness $\phi_{\mathrm{age}}(A_{ij}^t)=\exp(-\lambda_A A_{ij}^t/A_{\max})$ yields $\hat{u}_{ij}^t=\phi_{\mathrm{age}}(A_{ij}^t)(u_0+w_{\mathrm{sim}}\mathrm{sim}_{ij})-w_h\hat{h}_{ij}^t$. For atomic complete-set delivery with $k_i$ disjoint-shard carriers over payload $L_i$ and nominal vehicle capacity $C_{\mathrm{ref}}$, let $\hat{p}_{\mathrm{del}}(S,k)=\prod_{i\in S}\bigl[1-\exp(-k_i C_{\mathrm{ref}}/L_i)\bigr]$ and define the gain proxy
\begin{align}
\widehat{G}_j^t(S,\alpha,k)=\hat{p}_{\mathrm{del}}(S,k)\Bigl[&\sum_{i\in S}\alpha_{ij}\hat{u}_{ij}^t-\frac{\lambda_q}{2}\!\sum_{i\in S}\alpha_{ij}^2\nonumber\\
&-\lambda_{\mathrm{int}}\!\sum_{i<m}\alpha_{ij}\alpha_{mj}\Bigr].
\label{eq:surrogate}
\end{align}

\textbf{2) Clipped queue updates.} Index each queue $Z_\bullet$ ($\bullet\in\{B,E,\kappa,H\}$) by update count $n$, step size $\eta_\bullet>0$ and clip $Z_{\max}>0$. Proposal residuals are $g_B=\hat B/\bar B_j-1$, $g_E=\hat E/\bar E_j-1$, and $g_\kappa=\kappa-I$ ($I=1$ for a nonempty proposal or known delivery), so these signals can differ from realized traffic and service. For each newly released finite fusion label $H_n$, set
\begin{align}
q_n&=\min(q_{\max},1-1/\max(n_{\min},n)),\nonumber\\
g_{H,n}&=u_n+(H_n-u_n)_+/(1-q_n)-\varepsilon_j,\nonumber\\
Z_{\bullet,n}&=\min(Z_{\max},\max(0,Z_{\bullet,n-1}+\eta_\bullet g_{\bullet,n})).
\label{eq:queues}
\end{align}

Here $u_n$ is the empirical $q_n$-quantile of the first $n$ released probe differences (order statistic $1+\lfloor q_n(n-1)\rfloor$); excesses above $u_n$ incur a $1/(1-q_n)$ penalty. This varying-quantile action statistic differs from the fixed group tail in~\eqref{eq:c2}. With static prices $\gamma_B,\gamma_E,\gamma_H$, the target ranks templates via
\begin{align}
(\mathbf{P1}):\ \max_{a_j^t\in\mathcal{A}_j^t}\ & J_j^t(a_j^t)\triangleq V\,\widehat{G}_j^t(S,\alpha,k) - (Z_{B,j}^t+\gamma_B)\frac{\hat{B}(S)}{\bar{B}_j}\nonumber\\
& - (Z_{E,j}^t+\gamma_E)\frac{\hat{E}(S)}{\bar{E}_j} - (Z_{H,j}^t+\gamma_H)\,\widehat{r}_j^t(S,\alpha)\nonumber\\
& + Z_{\kappa,j}^t\,\hat{p}_{\mathrm{del}}(S,k) - \gamma_k\!\sum_{i\in S}(k_i-1),
\label{eq:p1}
\end{align}
where $\widehat{r}_j^t(S,\alpha)=\sum_{i\in S}\alpha_{ij}\hat{r}_{ij}^t+\rho_{\mathrm{int}}\sum_{i<m}\alpha_{ij}\alpha_{mj}\,\allowbreak\max(\hat{r}_{ij}^t,\hat{r}_{mj}^t)$ is a positive-loss proxy with a pair penalty, and abstention $S=\varnothing$ attains $J_j^t(\varnothing)=0$.

\begin{algorithm}[!b]
\caption{Harmfulness-Aware Relay Scheduling Algorithm}
\label{alg:lhjrf}
\small
\algrenewcommand\algorithmicrequire{\textbf{Input:}}
\algrenewcommand\algorithmicensure{\textbf{Output:}}
\algtext*{EndIf}\algtext*{EndFor}
\begin{algorithmic}[1]
\Require Summaries, contacts, probe feedback, budgets
\Ensure Requests $(S,\alpha,k)$, carriers $V$, updated models
\State $\Theta_j^0\gets 0,\ \mathcal H_j\gets\varnothing$ for each target $j$
\For{$t=0,\ldots,R-1$ at target $j$}
  \State Add labels with $r_{\rm gen}<t,\ r_{\rm avail}\le t$ to $\mathcal H_j$
  \State Update $(\hat h,\hat r)$ via Eq.~\eqref{eq:eb} and $\Theta_j$ via Eq.~\eqref{eq:queues}
  \State \hyperref[stage:a]{P2a}: $(S,\alpha,k)\gets\arg\max J_j^t$ via Eq.~\eqref{eq:p1}
  \If{$S\ne\varnothing$}
    \State \hyperref[stage:b]{P2b}: Assign carriers at contacts via Eq.~\eqref{eq:assign}
    \State Check caps before each frame in capped runs
  \EndIf
\EndFor
\State On receipt, buffer shards through training and drain
\State Fuse valid sets via Eq.~\eqref{eq:fusion} and schedule feedback
\State Discard incomplete sets at expiry
\end{algorithmic}
\end{algorithm}

\begin{proposition}[Finite-horizon queue accounting]
For $N>0$ updates of one queue with step $\eta>0$, let $c_n=(Z_{n-1}+\eta g_n-Z_{\max})_+$. Then
\begin{equation}
\frac1N\sum_{n=1}^N g_n\le \frac{Z_N-Z_0+\sum_{n=1}^N c_n}{N\eta}.
\label{eq:lyap_bound}
\end{equation}
\end{proposition}

\textit{Proof.} Lower projection can only increase the upper-clipped value. Hence $Z_n\ge Z_{n-1}+\eta g_n-c_n$. Sum over updates and divide by $N\eta$.

For realized residuals $g_n+e_n$ on the same clock, add $N^{-1}\sum_n e_n$ to the right side. Pending and missing labels are outside the risk sum. Neither clipping nor this inequality establishes long-run optimality, budget feasibility or a probabilistic risk guarantee.

\begin{figure*}[!t]
\centering
\begin{minipage}[t]{\columnwidth}
\centering
\includegraphics[trim=0 0 520.65bp 0,clip,width=0.97\linewidth]{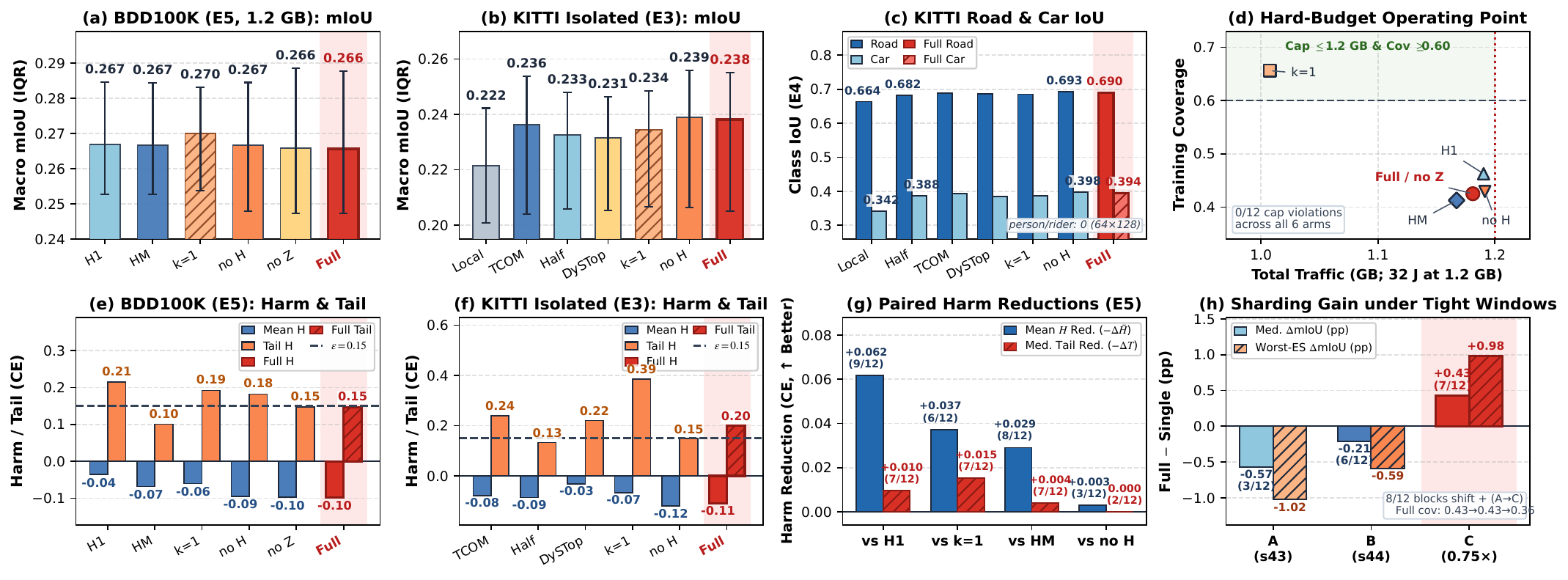}
\caption{Quality and harmfulness on BDD100K, 12 hard-budget blocks, and KITTI, 10 blocks with two folds each. (a,b) Mean block mIoU and interquartile ranges. (e,f) Mean harmfulness and worst-group tail. The dashed line marks 0.15.}
\label{fig:results}
\end{minipage}\hfill
\begin{minipage}[t]{\columnwidth}
\centering
\includegraphics[trim=506bp 0 0 0,clip,width=0.998\linewidth]{figures/experiments.pdf}
\caption{(c) KITTI road and car IoU. (d) Training coverage versus traffic, with limits at 0.60 and 1.2~GB; Full and NQ overlap. (g) Paired reductions in mean $H$ and median tail with block wins. (h) Full minus Single mIoU on traces A, B and C with shorter contacts on C.}
\label{fig:tradeoffs}
\end{minipage}
\end{figure*}

\subsection{Template Search and Carrier Assignment}
Algorithm~\ref{alg:lhjrf} assigns vehicles only after a request.

\phantomsection\label{stage:a}\textbf{P2a. Request selection.} From $m'$ visible summaries the target compares sets of up to $s_{\max}$ sources. For each set it tries weights from $\mathcal G_\alpha$ totaling at most $\alpha_{\rm tot}$ and up to $k_{\max}$ shards per source. It ranks these choices by \eqref{eq:p1}, including the option to request nothing at score zero. The request fixes model versions but leaves carrier identities open.

\phantomsection\label{stage:b}\textbf{P2b. Carrier assignment.} At contact event $e$, the source uses known remaining contact time to rank $n_e$ available vehicles by capacity. It keeps $a=\min(n_e,M)$ vehicles for $r_e$ unassigned shards, ranks ordered assignments of $r=\min(a,r_e)$ distinct carriers and retains the best $W$ candidates. Assignments stay fixed until fusion or expiry.

\textbf{Complexity.} With cached source scores and pairwise terms evaluated per template, the target and contact stages cost, respectively,
\[
O\!\left(\sum_{s=1}^{s_{\max}}\tbinom{m'}s (|\mathcal G_\alpha|k_{\max})^s s^2\right),\;
O(n_e\log n_e+P(r+\log P)),
\]
where $P=P(a,r)$ counts ordered assignments.

\section{Evaluation}
\subsection{Experimental Setup}
Five edge servers train a 19-class DeepLabV3--ResNet50 from a shared round-44 checkpoint. We use BDD100K~\cite{bdd} for training, $64\times128$ inputs, eight 202~s periods and up to nine drain periods. We quantize updates to INT8, compress them with zlib and set the lifetime to 1800~s. Offline content-hash and scene-group checks confirm zero image or group overlap across the 7,000 BDD100K training pairs, 144 BDD100K validation groups (153 scenes) and 200 KITTI scenes. We pair policies within blocks by initialization, local training schedule and contacts. Paired rollouts use $K=2$, $\gamma=0.9$, $P_{\rm tx}=P_{\rm rx}=0.02$~W, $n_0=2.0$, $Z_{\max}=5$, $q_{\max}=0.95$, $n_{\min}=4$, $(\eta_B,\eta_E,\eta_\kappa,\eta_H)=(0.35,0.35,0.25,0.50)$, $\mathcal{G}_\alpha=\{0.1,0.25,0.5\}$, $\alpha_{\mathrm{tot}}=0.75$ and $k_{\max}=3$ ($\le 91$ templates for $m'=2$). Disjoint probe groups supply delayed feedback while separate score groups measure harmfulness and final mIoU.

\begin{table}[H]
\centering\footnotesize
\caption{Replay design and method codes for Figs.~\ref{fig:results} and~\ref{fig:tradeoffs}.}
\label{tab:design}
\setlength{\tabcolsep}{3pt}
\begin{tabular}{ll}
\toprule
Setting & Protocol or decision rule\\
\midrule
BDD100K & 12 blocks, hard cap, 12 Mbps\\
KITTI & 10 blocks, two folds, soft budget\\
Full & Proposed method, up to three vehicles per source\\
S (Single) & Full with one vehicle per source\\
NQ (NoQueue) & Full without the dynamic harm price\\
NH (NoHarm) & Full without online harm feedback\\
H1 / HM & Half weights with one / multiple carriers\\
L / A / H / D & Local / affinity / half weights / DySTop\\
\bottomrule
\end{tabular}
\end{table}

Table~\ref{tab:design} lists the controls. NoQueue retains the static risk price and historical features. Half-1 and Half-M halve the external weights of the adapted affinity rule~\cite{affinity}. Both decide without probe labels. The KITTI replay includes common-environment adaptations of affinity and DySTop~\cite{dystop}. We compare methods within each protocol.

\subsection{Coverage under a Hard Budget}
BDD100K replays check remaining allowance before each frame (including signaling, retries and drain); at fixed endpoint power and 12~Mbps, 1.2~GB and 32~J are equivalent caps and all 72 runs satisfy them. Single reaches 0.60 coverage in 11/12 blocks (meeting both 0.60 coverage and the 0.15 tail threshold in six), whereas the other five policies stay below 0.60 in every block; regional quality floors in~\eqref{eq:c3} remain unverified.

\begin{table}[!t]
\centering\footnotesize
\caption{Hard-budget block means. $Q$ is macro mIoU, $T$ the worst group mean of $H$, and $C$ training coverage. Delivery is delivered/requested updates through drain on trace A, deduplicated by source, target and version within each block.}
\label{tab:budget}
\setlength{\tabcolsep}{3pt}
\begin{tabular}{lrrrrrr}
\toprule
Policy & $Q$ & Mean $H$ & $T$ & GB & $C$ & Delivery\\
\midrule
Full & 0.2656 & $-0.0974$ & 0.1471 & 1.181 & 0.425 & 426/508\\
Single & 0.2699 & $-0.0602$ & 0.1924 & 1.007 & 0.656 & 413/418\\
NoQueue & 0.2659 & $-0.0973$ & 0.1471 & 1.181 & 0.425 & 425/508\\
NoHarm & 0.2667 & $-0.0945$ & 0.1824 & 1.191 & 0.429 & 431/519\\
Half-1 & 0.2668 & $-0.0356$ & 0.2148 & 1.190 & 0.463 & 464/530\\
Half-M & 0.2667 & $-0.0684$ & 0.1005 & 1.167 & 0.413 & 434/506\\
\bottomrule
\end{tabular}
\end{table}

Table~\ref{tab:budget} separates eight-round training coverage from pooled delivery through drain: delivered sources may wait for set completion, and drain arrivals refine final models without raising training coverage.

\subsection{Tail Harmfulness Decomposition and Ablations}
Averaging losses over observed fusions per target and scoring group yields five shared keys per BDD100K block across Full, NoHarm, Half-M and Half-1, so the empirical upper 5\% equals the block maximum (averaged across blocks; this pooled diagnostic differs from per-target~\eqref{eq:c2} and contributing actions vary by policy).

Giving affinity multiple carriers cuts its tail in 8/12 blocks (Fig.~\ref{fig:results}~(e); mean paired difference $-0.1143$, median $-0.0056$). In block 10, one Half-1 action at ES3 incurs $H=6.0221$ in round 7 (group mean 1.5135 versus 0.1565 worst group under Half-M); leave-one-block-out means span $-0.1473$ to $-0.0014$, showing a persistent direction driven by rare spikes.

Full lowers mean harmfulness over Half-1, Single and Half-M in 9/12, 6/12 and 8/12 blocks (Fig.~\ref{fig:tradeoffs}~(g)), and cuts mean tail by 0.0353 over NoHarm at a cost of 0.11 mIoU percentage points (two blocks improve strictly, with a zero median difference). In block 01, NoHarm combines ES4 and ES2 at ES0 (weights 0.50 and 0.25), causing a round-4 spike $H=2.6084$ (group mean 0.7580 versus Full's maximum 0.1242 at ES1); omitting block 01 reverses the mean difference to $+0.0191$. Removing only the dynamic price alters 1.25\% of same-state actions, leaving Full and NoQueue with identical reported tails.

\begin{figure}[!t]
\centering
\includegraphics[width=0.86\columnwidth]{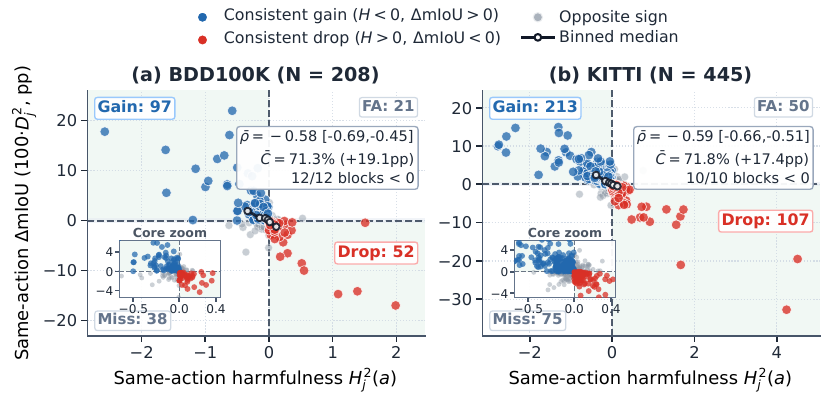}
\caption{Same-action paired harmfulness $H_j^2(a)$ versus matched mIoU change $100\cdot D_j^2(a)$ for Full on (a) BDD100K ($N=208$) and (b) KITTI ($N=445$). Shaded quadrants mark consistent signs; insets zoom the dense core.}
\label{fig:paired}
\end{figure}
\begin{table}[!t]
\centering\footnotesize
\caption{Same-action harmfulness vs.\ paired mIoU consistency across policies. $\bar{\rho}$ and $\bar{C}$ (excess over marginal $\bar{C}_0$) use isolated score sets; $\bar{\rho}_{\mathrm{pr}}$ maps online probe $H$ to disjoint score $\Delta\mathrm{mIoU}$.}
\label{tab:e7}
\setlength{\tabcolsep}{2.4pt}
\begin{tabular}{llrlrr}
\toprule
Domain & Policy & $N$ & $\bar{\rho}$ [95\% CI] & $\bar{C}$ ($+\Delta$pp) & $\bar{\rho}_{\mathrm{pr}}$\\
\midrule
BDD100K & Full & 208 & $-0.58$ [$-0.69,-0.45$] & 71.3\% (+19.1) & $-0.28$\\
BDD100K & NoHarm & 211 & $-0.55$ [$-0.64,-0.46$] & 72.9\% (+20.0) & $-0.33$\\
BDD100K & Single & 319 & $-0.53$ [$-0.62,-0.44$] & 72.2\% (+19.7) & $-0.27$\\
BDD100K & Half-M & 213 & $-0.37$ [$-0.54,-0.20$] & 63.8\% (+11.1) & $-0.22$\\
KITTI & Full & 445 & $-0.59$ [$-0.66,-0.51$] & 71.8\% (+17.4) & $-0.51$\\
KITTI & NoHarm & 446 & $-0.57$ [$-0.64,-0.50$] & 71.1\% (+16.0) & $-0.49$\\
\bottomrule
\end{tabular}
\end{table}
\subsection{Same-Action Harmfulness and mIoU Consistency}
To test whether short-horizon loss tracks accuracy on the same fusion without block-level confounding, we pair $D_j^2(a)$ with $H_j^2(a)$ on isolated scoring sets for every executed fusion (Fig.~\ref{fig:paired}, Table~\ref{tab:e7}). For Full, equal-block Spearman $\bar{\rho}=-0.58$ (95\% bootstrap CI $[-0.69,-0.45]$, 12/12 negative) on BDD100K ($N=208$) and $-0.59$ ($[-0.66,-0.51]$, 10/10) on KITTI ($N=445$), with sign agreement $\bar{C}=71.3\%$ ($+19.1$~pp over marginal) and $71.8\%$ ($+17.4$~pp), rising to $77.7\%$ and $78.6\%$ when $|100D_j^2|\ge0.5$~pp. Leave-one-block-out checks stay tight ($\bar{\rho}\in[-0.61,-0.55]$), time-aligned horizons strengthen to $\bar{\rho}=-0.62$ to $-0.76$, and large events ($|H_j^2|>0.8$) reach 100\% agreement (12/12 BDD100K, 32/32 KITTI, including NoHarm's block-01 spike $H=2.61\to-7.86$~pp). Road ($-0.33$/$-0.34$) and car ($-0.39$/$-0.33$) classes correlate negatively on both datasets.

Table~\ref{tab:e7} also explains why strong action-level alignment yields uneven block-level gains: small-probe cross-set transfer attenuates to $\bar{\rho}_{\mathrm{pr}}=-0.28$ on BDD100K ($-0.51$ on KITTI), and this observational correlation (plus feedback delay and subsequent local training) does not establish causal intervention effects.

\begin{table}[!t]
\centering\footnotesize
\caption{Contact sensitivity. Quality differences are in mIoU percentage points. Age and wait are 95th percentiles in seconds. Each trace uses 12 matched blocks.}
\label{tab:trace}
\setlength{\tabcolsep}{3.7pt}
\begin{tabular}{llrrrr}
\toprule
Trace & Full $-$ Single & Wins & Full $C$ & Age & Wait\\
\midrule
A, seed 43 & $-0.434$ & 3/12 & 0.425 & 540 & 205\\
B, seed 44 & $-0.122$ & 6/12 & 0.427 & 539 & 205\\
C, 75\% of A & $+0.051$ & 7/12 & 0.363 & 755 & 399\\
\bottomrule
\end{tabular}
\end{table}
\subsection{Sensitivity to Contact Windows}
Table~\ref{tab:trace} and Fig.~\ref{fig:tradeoffs}~(h) fix learning blocks while varying mobility: B changes the mobility seed and C shortens every window in A by 25\%, shifting the Full versus Single quality difference by $+0.484$ percentage points (8/12 blocks positive) and lifting mean worst-server mIoU (0.1935 versus 0.1837). However, waiting increases: on C, Single has a 447~s 95th-percentile use age and 0.579 coverage, while Full's tail rises from 0.1471 to 0.2346 (Half-M achieves 0.1255). All 20 directed server pairs retain at least two capable carriers, leaving sparser regimes open.

\subsection{Road Perception with Isolated Scoring}
We revisit 200 previously examined KITTI scenes~\cite{kitti} (seed 44) via two role-swapped folds per block (two probe and two scoring images per server), averaging paired differences across folds; permuting score labels in block 00 leaves Full and Single actions and final model hashes identical.

Road and car appear in 200 and 199 scenes (24.0\% and 6.2\% of valid pixels at $64\times128$). Full gains 2.62 road and 5.21 car IoU percentage points over Local (7/10 and 8/10 blocks) and beats Half on overall mIoU in 7/10 blocks. NoHarm slightly exceeds Full on road (0.6932 versus 0.6898), car (0.3983 versus 0.3945), overall mIoU (0.2389 versus 0.2381) and tail (0.1489 versus 0.1996), reflecting probe-size and domain factors. Person and rider occupy only 0.10\% and 0.03\% of valid pixels (43 and 21 scenes), yielding zero IoU for all policies and preventing vulnerable-road-user claims at $64\times128$.

\section{Conclusion}
In this paper, we proposed a harmfulness-aware vehicle-based relay scheme for collaborative autonomous driving. Our algorithm selects source models, fusion weights and carrier counts using delayed harmfulness feedback, then assigns model fragments at contact under per-frame budgets. On BDD100K, the scheme reduces worst-group harmfulness by 31.5\% relative to single-carrier affinity. Shorter contact windows favor multi-carrier sharding, while single-carrier scheduling retains higher mean quality and coverage on the original trace. On KITTI, road and car IoU improve by 2.62 and 5.21 percentage points over local training.

Paired harmfulness tracks matched mIoU change on both datasets, although small probe sets limit feedback benefits. Future work will enlarge probe sets and examine higher-resolution perception for vulnerable road users and sparser corridor topologies.

\end{document}